\documentclass[reprint,amsmath,amssymb,aps,nofootinbib,floatfix]{revtex4-1}
\usepackage{float}
\usepackage{bm}
\usepackage{graphicx}
\usepackage[colorlinks, linkcolor= blue, citecolor = blue, urlcolor=blue]{hyperref}
\usepackage{dcolumn}
\usepackage{stfloats}   
\usepackage{graphicx}
\usepackage{soul}

\expandafter\ifx\csname package@font\endcsname\relax\else
 \expandafter\expandafter
 \expandafter\usepackage
 \expandafter\expandafter
 \expandafter{\csname package@font\endcsname}%
\fi
\usepackage{times}
\begin{document}

\preprint{APS/123-QED}

\title{Chiromagnonics: Enantiomer selective asymmetry in spin wave propagation in planar chiral nanostructures}
\author{Diksha Prajapati$^{\rm{1}}$ and Chandrima Banerjee$^{\rm{1}}$}

\email{cbanerjee@iitk.ac.in}
\affiliation{$^{\rm{1}}$ Department of Physics, Indian Institute of Technology, Kanpur, Uttar Pradesh-208016, India
}


\begin{abstract}
We ask the question: can spin wave propagation be tailored through artificial geometric chirality? When chirality coexists with magnetic order, it gives rise to asymmetric properties for counter propagating waves --- chiromagnonics, with an asymmetry set by the wave vector direction and geometric handedness of the local spin orientation. Using micromagnetic simulations, we investigated magnetization dynamics in planar bicomponent magnonic crystals composed of U-shape nanostructures, enantiomeric inverted U-shape counterparts and reference ring-shape geometry. The magnetic ground states reveal chiral spin textures in the U-shaped structures, leading to pronounced nonreciprocity in the magnonic dispersion and spectral intensity. Remarkably, the nonreciprocity reverses upon mirroring the geometry but remains unchanged under magnetic-field reversal, pointing its inequivalence with field induced effect. The findings demonstrate geometry-controlled, field-polarity-independent nonreciprocal spin-wave dynamics, offering new opportunities for geometry-tunable chiromagnonic functionality.
\end{abstract} 
\maketitle
\section{Introduction}
Chirality, an intriguing property of an object that cannot be superimposed with its mirror image, has led to several enantiomer selective responses across a wide class of wave phenomena \cite{r1_molecular_light_scattering_2004,r2_chiral_phonons_Nat_Phys_2025}. While chirality is often linked with 3D helical or twisted geometries \cite{r3_chiral_scatterers_providing_negative_RI_bi-isotropic_media_2008,r4_3d_optical_metamaterial_with_negative_RI_2008,r5_Negative_RI_due_to_chirality_2009,r6_twisted-cross_photonic_metamaterials_2009,r7_Gold_helix_photonic_metamaterial_as_broadband_circular_polarizer_2009,r8_hybrid_nanocolloids_Nat_mat_2013}, in the past two decades the planar chiral systems have evolved as a medium for achieving a control over wave transmission and polarization of light \cite{r9_Optical_manifestations_of_planar_chirality_2003,r10_quasi-two-dimensional-planar-nanostructures_2005,r11_Optical-activity-in-planar-chiral-metamaterials-2007,r12_Optical-activity-in-extrinsically-chiral-metamaterial_2008,r13_Planar-chiral-metasurfaces_2022}. The confinement of the chiral nanostructures into a 2D plane exhibits a definite sense of twist that reverses when observed through different directions, which is in contrast for 3D systems where the twist remains intact. The potential of planar chirality has already been extensively explored in photonics, phononics and plasmonics, where it is utilized to engineer asymmetric wave propagation and enantiomer selective properties \cite{r14_extraordinary_optical_activity_2008,r15_Extrinsic_electromagnetic_chirality_2009,r16_Planar-plasmonic-chiral-nanostructures_2016,r17_plasmonic_slanted_nanoapertures_2018,r18_Planar-chirality_and_chiral-Fabry-Perot-cavities,r19_Chiral-topological-phononic-quasiparticles-in-enantiomeric-crystals}. In photonics, planar chiral metallic grating showed a rotation in polarization azimuth of diffracted light from the structure, including a change in sign of rotation for two enantiomeric forms \cite{r9_Optical_manifestations_of_planar_chirality_2003}. Subsequent investigations on other planar metasurfaces revealed pronounced asymmetric transmission of circularly polarized light, where transmission efficiency depends explicitly on direction of incidence (forward or backward) and the handedness of nanostructures \cite{r20_Asymmetric-wave-propagation-in-planar-chiral-fiber_2013,r21_Chiral_optical_response_of_planar_nanotrimers_2016,r22_Giant-intrinsic-chiro-optical-activity-in-planar-dielectric-nanostructures_2018}. Beyond photonics, chirality induced phenomenon has also been recognized in the phononic and plasmonic systems. Recent studies reported the emergence of chiral phonon modes where handedness of resulting mode is controlled by the sense of rotation of scatterers in a unit cell of phononic crystal. Rotated triangular holes in GaAs slab gives rise to valley states with a definite vortex chirality that reverses with rotation direction \cite{r23_GaAs_based_phononic_crystals_2019}. Similarly, rotated triangular pillars on silicon chips support gyral valley states of elastic waves, as observed experimentally \cite{r24_On-chip-valley-topological-materials-for-elastic-wave-manipulation_2018}. Beyond phononics, structural chirality also plays a vital role in plasmonics, where chiral plasmonic nanostructures offer an enantiomer selective response of scattered and transmitted lights, leading to highly asymmetric radiation patterns \cite{r25_Planar-plasmonic-chiral-nanostructures_2016,r26_Lattice-plasmon-induced-asymmetric-transmission-in-2d-chiral-array,r27_Unidirectional-chiral-scattering-from-single-enantiomeric-plasmonic-nanoparticles_2025,r28_Plasmonic_Metasurfaces_with_Structural-Chirality_and-Pseudo-Chirality_2026}. \par Spin-waves (SWs) \cite{r29_Magnonics_SW_on_nanoscale,r30_building_blocks_of_magnonics,r31_Magnon_spintronics,r32_SW_diode_and_circulator} the collective precession of magnetic moments in a magnetic material are considered promising carriers for low power data transfer in magnonic device architecture, and are natural candidates for chiral phenomena. Therefore it will be interesting to study the behavior of SW when it propagates in a medium with uniform, homogeneous structural chirality. Most existing approaches only indirectly address this topic through a variety of mechanisms at the interface such as Dzyaloshinskii–Moriya interaction (DMI) \cite{r33_dzyaloshinsky,r34_DMI_induced_by_symmetry_breaking,r35_DMI_Pt/Co/Ni_film,r36_i-DMI_asymmetric_SW_W/CoFeB/SiO2_heterostructure,r37_i-DMI_Pt/CoFeB_films} and dipolar coupling in bilayer system \cite{r38_magnetic_bilayers,r39_nonreciprocal-sw-propagation-in-SmCoFe-bilayers}, which implies material dependent intrinsic phenomena. Nevertheless, the effect of pure geometric chirality of a planar spin texture in a single ultrathin film --- with no DMI and no layering --- has remained open. In our earlier work we have shown asymmetric spin-wave transport in geometrically asymmetric lattice arrangements where the symmetry of the chiral arrangement itself is broken \cite{r40_diksha_chiral_swastik_magnonic_crystal}. Here we address the more fundamental case of a uniform chiral crystal in which every unit cell carries the same geometric handedness.
\par In this work, we demonstrated that in a homochiral magnonic medium SWs exhibit a chiromagonic response, i.e., for one wave-vector direction SW propagates efficiently whereas for the other wave vector the propagation is suppressed, which produces a directional amplitude contrast up to 30\%. We constructed an all-chiral planar magnonic crystal (PMC) in which every unit cell is a U-shaped nanostructure, all with the same geometric handedness. The shape anisotropy in each arm incurs a chiral spin texture onto otherwise achiral U-shape geometry with a well-defined chirality order parameter \textit{w} $\neq0$, uniform throughout the lattice. Using micromagnetic simulations and symmetry-based analytical theory we studied the role of magnetic chirality in spin-wave propagation dynamics in three lattices: (i) magnonic crystal consisting of U-shape elements (ii) magnetically enantiomer crystal with inverted U-shape elements (iii) achiral reference crystal having ring shape elements. Upon switching from the U-crystal to the enantiomeric inverted U-crystal (all cells with opposite handedness) exactly reverses the nonreciprocal properties, while an achiral ring-lattice reference shows no asymmetry. Crucially, the asymmetric response is robust against reversal of the external magnetic field, confirming that it originates from the geometric handedness of the lattice and not from field-induced effects. This work introduces structural chirality as a wave manipulation tool in magnonics which potentially enables flexible and cost effective route for building essential components for magnonic computation such as magnonic diode and directional filters. 

\maketitle
\section{SYSTEM AND METHODOLOGY}
\begin{figure}[t]
\centering
\includegraphics[width=1.02\linewidth]{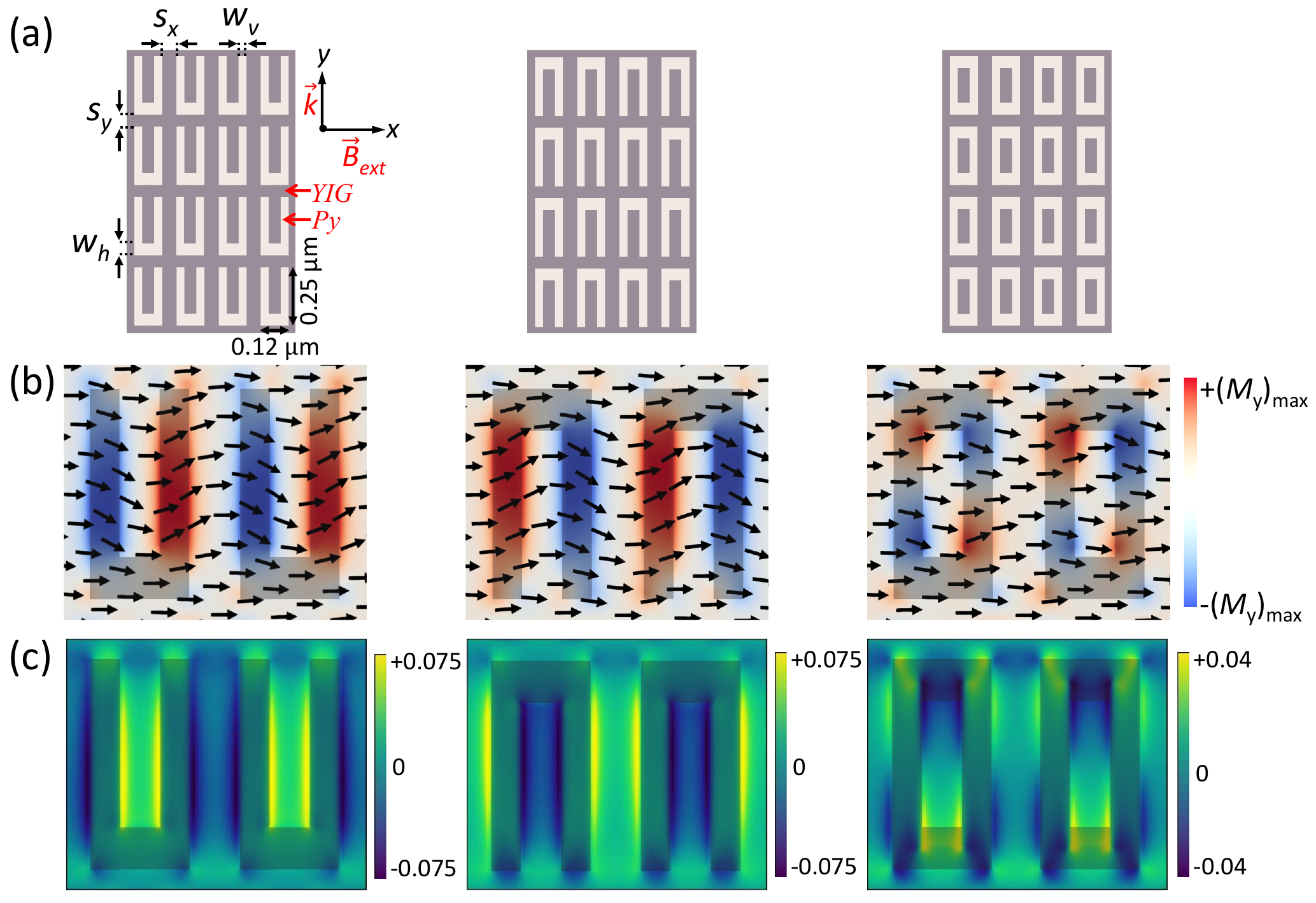}
\caption{Schematic diagram of U-crystal, inverted U-crystal, reference crystal with ring shape elements (left, middle and right panels respectively). (b) Magnetic ground state spin configuration under external magnetic field $B_{ext}$ = 180 mT for the three PMCs. The spatial variation of $M_y$ is shown by the color map and the elements are indicated by the gray shade as a guide to eye. (c) The corresponding spatial profile of the chirality order parameter shown in colormap.}
\label{FIG. 1.}
\end{figure}

A schematic of the three bicomponent PMC geometries under consideration is shown in Fig.~\ref{FIG. 1.}(a): (i) planar magnonic crystal consisting of U-shape elements (ii) enantiomeric crystal with inverted U-shape elements (iii) achiral reference crystal with ring shape elements (left, middle and right panel respectively). In all these three geometries nanostructures made up of permalloy (Py) are embedded inside a yttrium iron garnet (YIG) grid. Total thickness of planar geometry is 20 nm. The dimension of each nanostructure was $120\times250 \text{nm}^{2}$ along \textit{x} and \textit{y} directions, separation between two consecutive elements along \textit{x}-axis (${s_{x}}$) and y-axis (${s_{y}}$) was set to 60 nm and 50 nm respectively. Width of vertical arms was set to (${w_{v}}$) 35 nm, whereas for horizontal arms (${w_{h}}$) it was 50nm. Although a U-shape is geometrically symmetric, the shape anisotropy imprints a definite sense of spin rotation across the orthogonal arms. As a result, this geometry naturally supports a certain handedness, which can be reversed in its enantiomeric counterpart (inverted U-shape), enabling a one-to-one comparison between both the structures. In contrast, ring-shape acts like a closed symmetric structure without any definite directional preference and serve as a reference geometry to clearly separate out the geometry induced changes. Micromagnetic simulations were carried out using GPU accelerated finite difference discretization program MuMax3 \cite{r41_design_and_verification_of_MuMax3_2014,r42_fast_mumax3_simulation_2018}. It computes time and space dependent magnetization evolution {\textit{m}(\textit{r},t)} by solving Landau-Lifshitz-Gilbert (LLG) equation, given as \[\frac{dm}{dt} = -\gamma (m \times H_{eff}) + \alpha \left( m \times \frac{dm}{dt} \right)\] 
\par Here, the first term corresponds to conservative magnetic field torque acting on normalized magnetization vector $m = \mathrm{M} / \mathrm{M}_{\mathrm{s}}$ resulting in a precession around effective magnetic field $H_{eff}$ and second term represent dissipative intrinsic damping torque which tries to orient magnetization along the direction of $H_{eff}$. The effective magnetic field includes contribution from exchange, dipolar, Zeeman interactions and anisotropy field, and could be expressed as \[ H_{eff} = H_{exchange} + H_{dipolar} + H_{Zeeman} + H_{anisotropy}\] Gyromagnetic ratio and Gilbert damping parameter are denoted by $\alpha$ and $\gamma$ respectively. Material parameters used for Py and YIG in simulation were saturation magnetization $M_{s\mathrm{Py}} = 800\times10^3$ A/m, $M_{s\mathrm{YIG}} = 143.2\times10^3$ A/m and exchange stiffness $A_{\mathrm{Py}} = 13\times10^{-12}$ J/m, $A_{\mathrm{YIG}} = 3.3\times10^{-12}$ J/m, exchange coupling between Py and YIG region $(A_{ex})_{\mathrm{Py,YIG}} = 10\times10^{-12}$ J/m. Total geometry was considered to be 720 nm$\times$9600 nm$\times$20 nm along \textit{x}, \textit{y} and \textit{z} directions and the sample was discretized into total 230$\times$3072$\times$1  cells resulting in cell dimension of 3.13$\times$3.125$\times$20 nm$^3$. Periodic boundary conditions were applied along both \textit{x} and \textit{y} directions with five sample repetition. The Gilbert damping coefficient was set to be 0.008. The magnetic ground state was relaxed from a slightly misoriented initial magnetic state by applying a magnetic field $B_{ext}$= 180 mT along \textit{x}-direction. To obtain magnetization dynamics in the Damon-Eshbach geometry , a temporally varying rf excitation was applied through a thin stripe antenna of width 20 nm positioned at the middle of the structure. The excitation was applied in the form of temporally varying sinc pulse of mathematical form $B_{ext}= B_{o} {Sinc} (2\pi f_{max}(t-t_{o}))$ where, $B_{o}$=10 mT is the pulse amplitude, $t_{o}$=5 ns is the time offset, and $f_{max}$=20 GHz is the maximum cutoff frequency. The total simulation duration was 20 ns and the dynamic magnetization states \textit{m}(\textit{r},t) were recorded at an interval of 10 ps and later used for calculating spin-wave dispersion and spatial amplitude distribution across the sample. To derive SW dispersion relation (frequency vs wavevector dependence) a 2D fast Fourier transform (FFT) was carried out over the dynamic magnetization states after subtracting initial ground state contribution. For computing SW spectral amplitude distribution profile, we first determined the excitation spectrum of the entire system by taking FFT of spatially averaged magnetization deviation, given as $m_y$ (\textit{t}) - $m_y$ (\textit{t} = 0). Subsequently, corresponding to each resonant frequency the SW amplitude is obtained by taking FFT of the dynamic magnetization across each cell in the simulation grid.

\section{Results and discussion}
\subsection{Ground state magnetic texture and scalar spin chirality}
Fig.~\ref{FIG. 1.}(b) shows the ground state magnetic configurations for the three PMCs under external bias magnetic field $B_{ext}$ = 180 mT in \textit{x}-direction. Due to dipolar shape anisotropy, an in-plane spin texturing takes place which preferentially aligns spins along the easy axis of each arm of the nanostructures. As a result, for all three PMC geometries horizontal arms favour $\mathit{m}\parallel \hat{x}$ whereas vertical arms adopt $\mathit{m}\parallel\pm\hat{y}$ (up or down). Importantly, bending of spins along the arms of the nanostructures imparts a well-defined sense of spatial rotation across each unit cell. For PMC consisting of U-shape elements, on moving from left to right arm the bending is counterclockwise, whereas for its enantiomeric crystal the bending reverses and become clockwise. In contrast, for reference crystal the spatial bending of spins takes place in both directions: in upper half of the structure the bending is clockwise whereas in lower half it is counterclockwise, leading to an overall cancellation, thereby no net directional preference. This spatial deviation of spins from \textit{x}-axis is captured by \textit{y}-component of magnetization ($M_y$), as shown by the colormap in Fig.~\ref{FIG. 1.}(b). We quantify this chirality of spins by an order parameter \[ \textit{w}(\mathbf{r}) = \left[m_0 \times \partial_x m_0 \right]_z \] This measures how strongly the spin direction rotates across the structure and the sign of \textit{w} indicates the handedness of the texture. In this framework, exchange energy is directly proportional to $\textit{w}(\mathrm{r})^2$ term. Fig.~\ref{FIG. 1.}(c) shows the computed \textit{w}(r) profiles for the three PMCs under consideration. Here, the positive (negative) regions show counterclockwise (clockwise) bending of spins, while values close to zero represents regions with negligible bending. Evidently, the sign of \textit{w} is reverse everywhere for the PMC with U-shape elements and its enantiomer. As for the  reference ring crystal net bending across the unit cell comes out to be zero. The distinct chiral bending of spins observed in all three geometries of PMC (Fig.~\ref{FIG. 1.}(a)) results into a different local magnetic environment for the propagating SWs which eventually affects the SW dynamics, as we will see in the following sections.

\subsection{Enantiomer selective band structure}
To investigate how the chiral bending influences SW dynamics we studied the magnonic band structure characteristics for the three geometries of PMC, as shown in Figure~\ref{FIG. 2.}. SWs were excited in Damon-Eschbach configuration where the propagation direction (along \textit{y}-axis) is perpendicular to external bias magnetic field (\textit{x}-axis). For the U-crystal (Fig.~\ref{FIG. 2.}(a)), several dispersion bands are observed, which exhibit pronounced asymmetry for SW propagating along +\textit{y} direction (+\textit{k}) and -\textit{y} direction (-\textit{k}). The most distinctive feature is the unequal spectral intensity of counter-propagating modes, together with asymmetric curvature and band profile about the Brillouin-zone center. Since the excitation antenna is identical for both directions, this asymmetry reflects the different coupling of the positive and negative wave vectors to the chiral magnetic texture. Upon replacing the PMC with its enantiomeric inverted U-crystal (Fig.~\ref{FIG. 2.}(b)), interestingly, a reversal in SW propagation asymmetry is captured. On the other hand, PMC with ring shape nanostructures displays an entire symmetric dispersion for +\textit{k} and -\textit{k} (See Fig.~\ref{FIG. 2.}(c)), confirming that the observed nonreciprocity originates from the handedness of the equilibrium magnetic texture rather than from the lattice periodicity alone. Additionally, the dispersion asymmetry also points that the associated dynamic energy distribution should also be directional. To get better insight into the underlying mechanism of this behaviour, we next examine the spatial profiles of resonant SW modes and their corresponding energy distribution.
\onecolumngrid
\vspace*{\fill}
\begin{center}
\includegraphics[width=\linewidth]{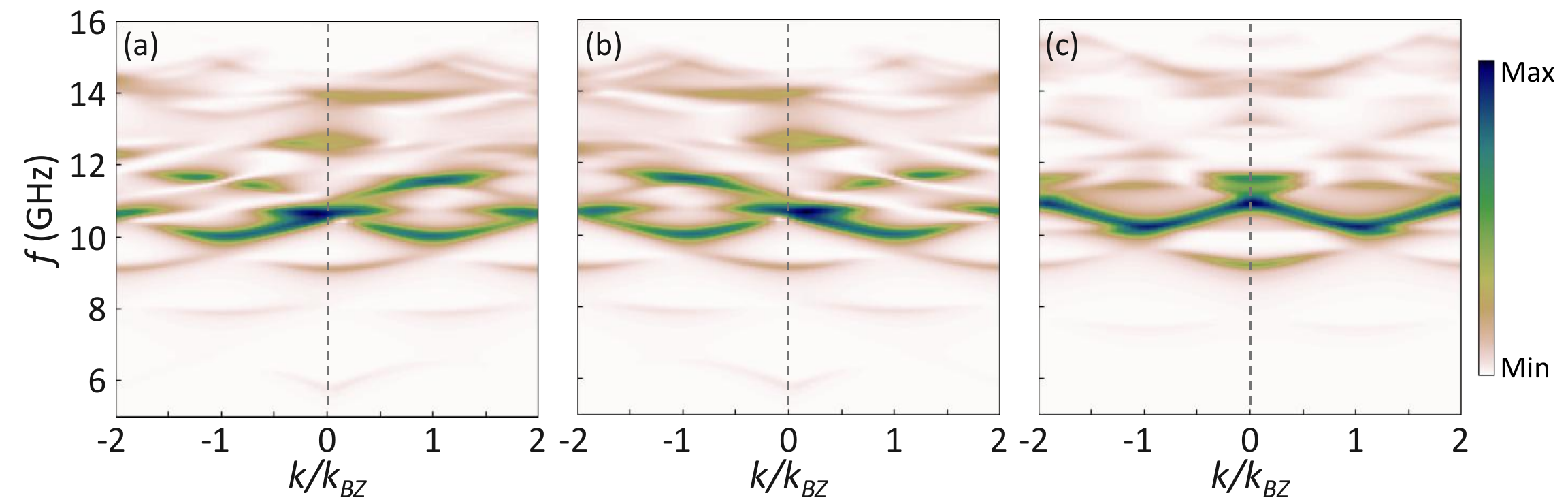}
\end{center}
\makeatletter\def\@captype{figure}\makeatother
\caption{Simulated magnonic band structure upto second Brillouin zone boundary for (a) U-crystal (b) inverted U-crystal and (c) ring-shape nanostructures. }
\label{FIG. 2.}
\clearpage
\twocolumngrid

\subsection{Directional amplitude contrast and energy distribution}

\begin{figure}[h]
\includegraphics[width=\columnwidth]{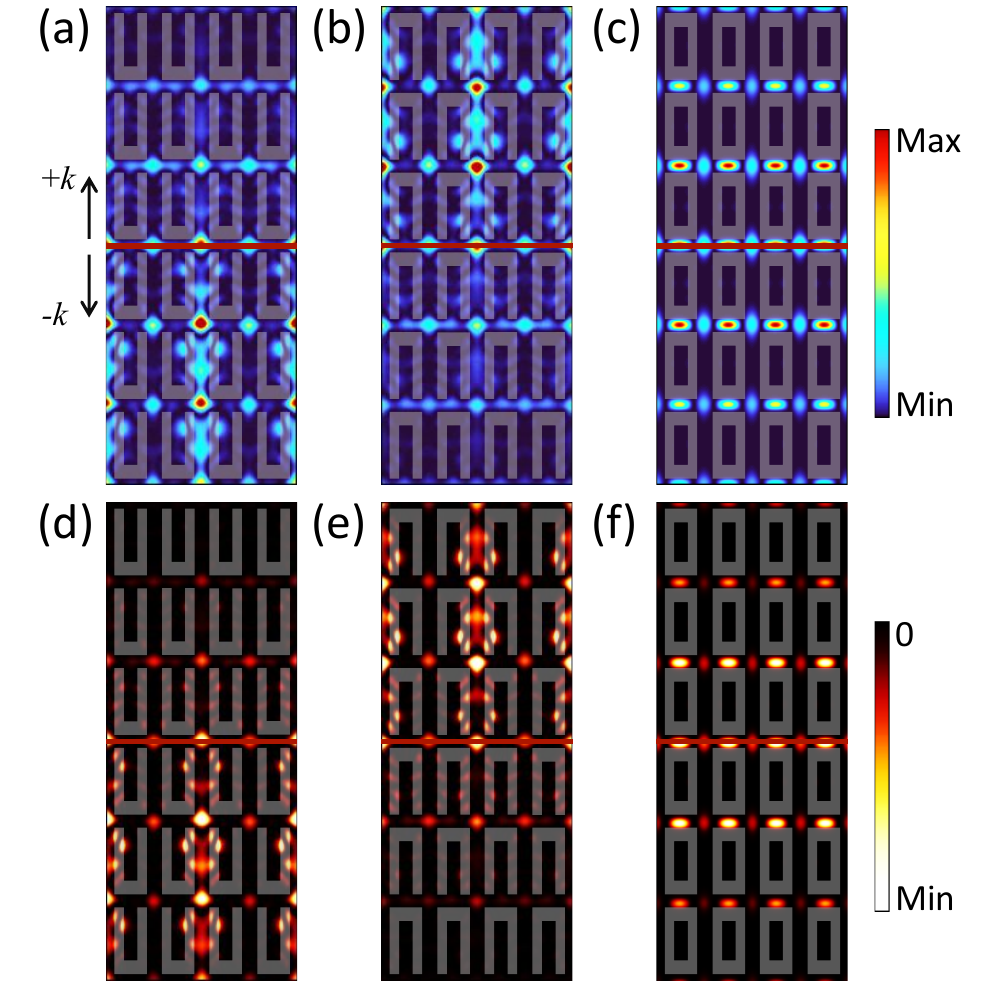}
\caption{Spatial spin wave amplitude profile of spin wave mode at 11.6 GHz frequency for $B_{ext}$=180 mT in planar magnonic crystal having (a) U-shape (b) inverted U-shape (c) ring-shape nanostructures. Corresponding dynamic dipolar energy profiles in PMC with (d) U-shape (e) inverted U-shape (f) ring-shape nanostructures. The excitation antenna is shown by red line in the middle. The locations of the nanostructures are indicated in gray shades within the mode profiles as a guide to eye.}
\label{FIG. 3.}
\end{figure}

The simulated spatial amplitude profiles (which is also the spin angular momentum density $\textit{S} \propto \operatorname{Im}(m^* \times m)$ \cite{r43_orbital_angular_momentum_of_electromagnetic_waves} of the resonant SW mode at 11.6 GHz and its corresponding dynamic energy distribution for all three geometries of PMC are shown in Figure~\ref{FIG. 3.}.
\begin{figure}[t]
\centering
\includegraphics[width=\linewidth]{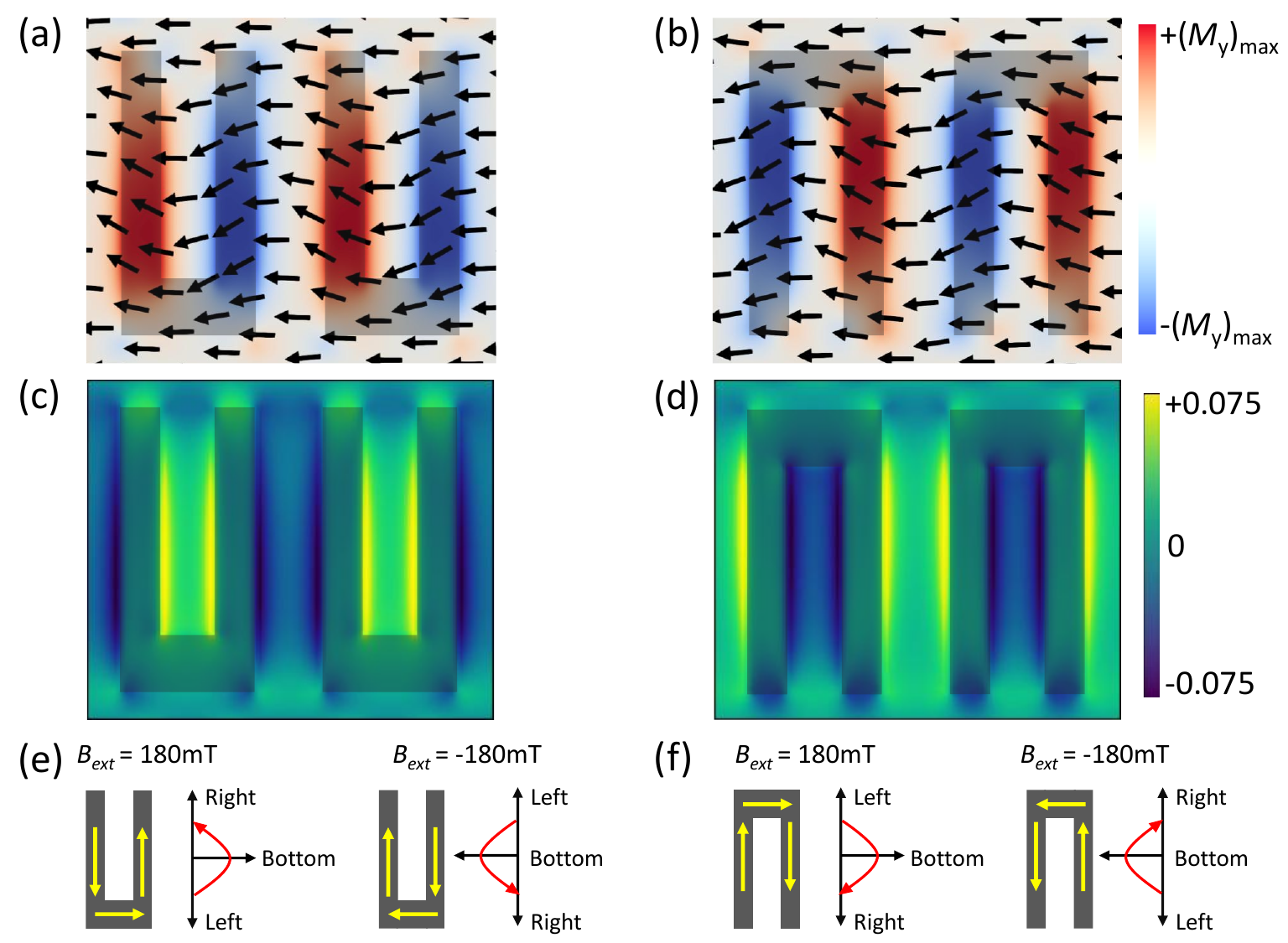}
\caption{Magnetic ground state spin configuration under external magnetic field $B_{ext}$ = -180 mT for (a) U-crystal and (b) inverted U-crystal. The spatial variation of $M_y$ is shown by the color map and the elements are indicated by the gray shade as a guide to eye. (c) and (d) The corresponding spatial profile of the chirality order parameter shown in colormap for $B_{ext}$=-180 mT. Despite the reversal of $B_{ext}$ the local spin bending profiles remains unchanged. (e) and (f) schematic of the spin texture under $B_{ext}=\pm$180 mT for U-crystal and inverted U-crystal respectively. For U-shape the spin bending is always counterclockwise on going from left to right arm of the nanostructure and for inverted U-shape bending is clockwise.}
\label{FIG. 4.}
\end{figure}
The amplitude profiles of other modes are presented in Supplementary Information. SWs are excited using a thin strip antenna indicated by a red stripe placed in the middle of sample. This permits SWs to propagate simultaneously along +\textit{y} and -\textit{y} directions, with their intensity encoded in the colormap. The periodic arrangement of nanostructures causes scattering and interference of SW, resulting into quantized propagating modes within the lattice. For the 11.6 GHz mode, the SW amplitude was primarily confined along vertical YIG channels in between two nanostructures. Though the SWs were launched uniformly along \textit{y}-direction, a pronounced difference in the propagation characteristics was observed for the three geometries of PMC. For the U-crystal, the preferred propagation of SW mode was along -\textit{y}-direction whereas it is strongly suppressed along +\textit{y}-direction (See Fig.~\ref{FIG. 3.}(a)). When the lattice chirality was reversed in the inverted U-crystal, the wave propagation asymmetry also flipped dramatically, with mode predominantly propagating in +\textit{y}-direction (Fig.~\ref{FIG. 3.}(b)). In contrast, a symmetric power distribution was observed for ring-shape elements as shown in Fig.~\ref{FIG. 3.}(c) where the wave propagates along $\pm$\textit{y}-direction in a chirality-free lattice environment. To quantify the asymmetric SW propagation, we calculated the normalized difference in the intensities of the spin waves propagating along the +\textit{y} and -\textit{y} directions perpendicular to the excitation antenna, expressed as the asymmetry ratio: \[\Delta A = \frac{A(-k) - A(+k)}{A(-k) + A(+k)}
\] Here, \textit{A}(+\textit{k}) and \textit{A}(-\textit{k}) are the SW amplitudes for the opposite wave vectors propagating along +\textit{y} and -\textit{y} direction respectively. The asymmetry ratios calculated at 11.6 GHz for the PMC composed of U-shape, inverted U-shape and ring shape elements are denoted as $\Delta A^{\mathrm{U}}$, $\Delta A^\mathrm{\bar{U}}$ and $\Delta A^{\mathrm{Ring}}$ respectively. Our finding reveals that $\Delta A^{\mathrm{U}}$ = - $\Delta A^\mathrm{\bar{U}}$ and $\Delta A^{\mathrm{Ring}} \approx 0$, with $|\Delta A| \approx 30\%$ for chiral crystals, indicating a pronounced asymmetry in the SW propagation. \par Figs.~\ref{FIG. 3.}(d)--\ref{FIG. 3.}(f) depict the corresponding spatial dynamic dipolar energy $E_d = -\mu_0 / 2 \, m \cdot h_{\text{dip}}$ profiles across the three PMCs. Interestingly, they follow the amplitude distribution discussed above, with the energy being lower for the SW propagation direction in the chiral crystals. The correspondence between the SW amplitude and dipolar energy profiles points that the propagation asymmetry actually stems from the dipolar coupling of the SWs with the chiral nanostructures. This will be discussed in more detail later in this article.

\subsection{Robustness under magnetic field reversal}
The results shown in this study collectively reveal how artificially created planar chiral spin texture give rise to asymmetric spin wave transport via the dipolar interactions. This naturally leads to the notion that the asymmetry can be reversed by reversing the global magnetization, i.e., altering the macroscopic magnetization state. Surprisingly though, upon reversing the magnetic field, reported SW dynamics in this study remains invariant, which is a key discriminator between geometric and field induced mechanisms. \par Figure \ref{FIG. 4.} examines the evolution of local spin texture when the external bias field is switched to $B_{ext}$ = -180 mT. For both U-crystal as well as inverted U-crystal, as $B_{ext}$ is reversed, the global magnetization reverses, altering the macroscopic magnetic state (Figs. \ref{FIG. 4.}(a) and \ref{FIG. 4.}(b) respectively). However, the sign of \textit{w}, i.e. the overall sense of spatial rotation of spins remains unchanged in this operation. This is presented by the local profile of \textit{w}(r) in Figs. \ref{FIG. 4.}(c) and \ref{FIG. 4.}(d) and can be understood from the fact that \textit{w} is quadratic in $m_{0}$ and thus invariant under global sign reversal. For convenience, schematic of the spin texture in the chiral nanostructures for $B_{ext}=\pm$180 mT and the corresponding sense of spin rotation are also demonstrated in Figs.~\ref{FIG. 4.}(e)--\ref{FIG. 4.}(f). Clearly, for both polarities of external bias the spin texture retains anti-clockwise (clockwise) bending of spins from left to right arm in U-shape (inverted U-shape) geometry. This indicates that the chirality of the spin texture, and with it the full chiromagnonic response, is preserved under field reversal. This invariance has no counterpart in DMI-based or field-induced nonreciprocity mechanisms, where the frequency splitting reverses with the field direction \cite{r37_i-DMI_Pt/CoFeB_films,r45_asymmetric_SW_dispersion_due_to_DMI,r44_iDMI_perpendiculary_magnetized_ultrathin_films,r44_iDMI_perpendiculary_magnetized_ultrathin_films,r45_asymmetric_SW_dispersion_due_to_DMI,r46_SW_nonreciprocity_AFM_coupled_multilayers_dipolar_and_iDMI}.

\subsection{Symmetry Based Theory}
Here we attempt to explain our observed results using symmetry based simple analytical theory. Our findings reveal three linked facts: (i) spin waves in the U-crystal prefer one propagation direction, (ii) this preferred direction reverses for the enantiomeric lattice, and (iii) it is not affected by reversing the polarity of the bias field, even though the static magnetization configuration itself flips. All these indicate that the spin-wave directionality is controlled by the geometric handedness of the chiral spin texture, not by the direction in which the spins point. \par With excitation antenna placed in the middle of the lattice the spin waves were launched symmetrically along the +\textit{y}(+\textit{k}) and -\textit{y}(-\textit{k}) directions. As excited identically, wave vectors +\textit{k} and -\textit{k} are equivalent, but they become inequivalent on encountering the chiral lattice as they sample a sequence of nanostructures with opposite handedness: +\textit{k} faces U-shape ($\mathrm{\cup}$) whereas -\textit{k} encounters inverted U-shape ($\mathrm{\cap}$) elements. As the dynamic dipolar field of the SW couples to the handedness of the underlying texture, the corresponding dipolar energy becomes nonreciprocal. For one direction, the dynamic dipolar coupling is favourable and the mode propagates efficiently; for the other, the coupling is unfavourable and that direction is suppressed. The dynamic dipolar energy can therefore be considered having contribution of  a chiral part.\[ E_{\text{dip}}(k) = E_{\text{chiral}}(k) + E_{\text{reciprocal}}(k)
\] Here, $E_{\text{reciprocal}}(k)$ is symmetric in \textit{k} having no directional preference and $E_{\text{chiral}}(k)$ is the chiral term which is odd under both: reversal of propagation direction $k \to -k$ and the mirror inversion of lattice, while remaining unchanged under field reversal. Schematically, the direction-dependent part of the dynamic dipolar energy takes the form \[\Delta E(k) \propto \operatorname{sgn}(k) \times w\] where the proportionality constant essentially contains the strength of dynamic dipolar coupling of the corresponding SW mode. Evidently, a change in the preferred wave vector direction (i.e., lower energy state) solely requires a mirror operation on the structural geometry. Hence, unlike Dzyaloshinskii-Moriya interaction induced nonreciprocity, the observed asymmetric wave characteristics in this work manifests a geometry-locked, field-polarity-independent spin-wave nonreciprocity. In this sense, $\operatorname{sgn}(k) \cdot w$ acts as an in-plane analogue of pseudoscalar $\operatorname{sgn}(k) \cdot W$ which dictates asymmetric wave transmission in planar chiral photonic media \cite{r47_Asymmetric-propagation-of-ema-waves-through-planar-chiral-structure}.

\section{CONCLUSION}
In conclusion, we constructed a homochiral magnonic medium by periodic geometric patterning and employing micromagnetic simulations, characterized the asymmetric spin wave transport. Among the three geometries considered, the U-crystal and inverted U-crystal possess opposite handedness (chirality) in the spin configuration, shown by opposite sign of chirality order parameter, whereas, for ring-shape elements this value is close to zero, indicating absence of handedness. This geometry induced local chirality provides unique magnetic environment and gives rise to asymmetric dynamic dipolar coupling for the waves travelling perpendicular to the excitation antenna, thereby breaking the equivalence between the positive and negative wave vectors. This yields asymmetric magnonic band structure for the U-crystal. The asymmetry reverses completely in the enantiomeric crystal, whereas the reference magnonic crystal with ring-shape elements shows symmetric propagation characteristic. Real space spin wave spatial amplitude profile reveals that wave propagation is strongly suppressed in one direction while allowed in the opposite direction, confirming the strong directional control solely by chiral pattering in the lattice. Noticeably, although ground state magnetic configuration reverses under external magnetic field, the sense of chirality as well as the nonreciprocity remains unchanged, confirming that they originate from the geometric handedness of the lattice and not from field-induced effects. Finally, our results highlight chiral spin texturing as robust platform for spin wave directional transport and establishes new frameworks for chirality engineered magnonic devices for future wave-based information processing technologies. 
\begin{acknowledgments}
D.P. gratefully acknowledges the Institute fellowship from
IIT Kanpur. C.B. is thankful to IIT Kanpur for the Research
Initiation Grant (Grant No. IITK/PHY/2023118) and ANRF
India for Prime Minister Early Career Research Grant
(Grant No. ANRF/ECRG/2024/004406/PMS).
\end{acknowledgments}
\makeatletter
\def\bibsection{\par\vspace{12pt}\noindent\rule{0.5\columnwidth}{0.4pt}\par\vspace{6pt}}
\makeatother

\end{document}